\documentclass[prb,showpacs,twocolumn,floats,10pt,aps,citeautoscript,longbibliography,doi,superscriptaddress]{revtex4-2}
\usepackage{dcolumn}
\usepackage{amsmath}
\usepackage{mathrsfs}
\usepackage{amsfonts}
\usepackage{braket} 
\usepackage[dvipsnames]{xcolor}
\usepackage{enumitem}
\usepackage{graphicx}
\usepackage{float}
\usepackage{tikz}
\usepackage{comment}

\usepackage{amsmath} 
\usepackage{amssymb}
\usepackage{mathrsfs} 
\usepackage{bbm}  
\renewcommand{\vec}[1]{{\boldsymbol{#1}}} 

\usepackage[normalem]{ulem} 

\allowdisplaybreaks 
\usepackage{enumitem} 

\usepackage{scalefnt} 

\RequirePackage[hyperindex,colorlinks,bookmarksnumbered, plainpages=true,pdfstartview=FitH]{hyperref}
\hypersetup{linkcolor=blue,urlcolor=blue,citecolor=blue}
\usepackage{hyperref}

\makeatletter
\def\maketitle{
\@author@finish
\title@column\titleblock@produce
\suppressfloats[t]}
\makeatother

\RequirePackage[
  hyperindex,colorlinks,bookmarksnumbered,
  plainpages=true,pdfstartview=FitH]{hyperref}
\hypersetup{linkcolor=blue,urlcolor=blue,citecolor=blue} 

\begin{document}

\title{Spin-density functional for alternating Heisenberg spin-chains}

\author{Felipe D. Picoli}
\affiliation{Instituto de Física de São Carlos, Universidade de S{\~a}o Paulo, 780, 13560-970, São Carlos, São Paulo, Brazil}

\author{Rinaldo W. Montalv\~ao}
\affiliation{Gain Therapeutics Sucursal Espa{\~n}a, Barcelona Science Park, Baldiri Reixac 4-10, 08028, Barcelona, Spain}

\author{Valter L. Libero}
\affiliation{Instituto de Física de São Carlos, Universidade de S{\~a}o Paulo, 780, 13560-970, São Carlos, São Paulo, Brazil}

\begin{abstract}
Using the Density Matrix Renormalization Group (DMRG) procedure for the one-dimensional Heisenberg model, we obtain 
the ground-state energies for antiferromagnetic open chains with spins 1/2, 1, and 3/2 with alternating bond interactions. We propose an approximate analytical expression for the ground-state energy as a function of the dimerization parameter, which reproduces the DMRG data within the accuracy \(1\%\) for chains in the thermodynamic limit. Furthermore, by incorporating this function into Density Functional Theory (DFT) via a local-spin approximation (LSA) for the correlation energy, we derive a compact 
and analytical expression that yields good estimates for the ground-state energy of finite inhomogeneous chains. We also applied the functional to estimate the ground-state energy of an island of spin-1 surround by chains of spin-1/2. Our DMRG results for this highly inhomogeneous system support the functional approach.

\begin{center}
(Dated: \today)
\end{center}
\noindent 
\end{abstract}

\maketitle

\section{Introduction}\label{sec:intro}

The study of low-dimensional spin systems remains a central focus in the physics of strongly correlated systems. Model Hamiltonians of Heisenberg type are widely used to describe antiferromagnetically coupled spin chains, whose applications range from low-dimensional materials~\cite{singh2025magnetic,souza2020exact,venkatesh2020magnetic} to modern protocols for quantum information and 
computation~\cite{irene,marchukov2016quantum}.

In general, theoretical investigations of spin chains rely on sophisticated numerical techniques, such as group theory~\cite{li2023resolution}, quantum Monte Carlo methods ~\cite{florez2013magnetic}, exact diagonalization \cite{wu2006quasi}, or the Density Matrix Renormalization Group (DMRG)~\cite{lou,peters2012ground}. However, the significant computational cost required by these approaches limits the complexity and size of tractable systems, often necessitating idealized spatial symmetries that are absent in realistic materials ~\cite{singh2025magnetic,souza2020exact,venkatesh2020magnetic,florez2013magnetic,wu2006quasi}. Indeed, contemporary developments in condensed matter and quantum technologies frequently feature spatial inhomogeneities, including spin impurities, bond defects, and finite-size boundary effects.

Density Functional Theory (DFT)~\cite{hohenberg1964inhomogeneous}, on the other hand, is widely used in materials science to investigate realistic electronic and material properties from first principles. The same theoretical framework can be formulated for lattice spin models, as proven by a Hohenberg-Kohn-like theorem for the Heisenberg Hamiltonian~\cite{capelle2013density,klaus1}. Analogous to the well-known local density approximation (LDA) in electronic systems, a Local Spin approximation (LSA) can be constructed by partitioning the total energy into mean-field and quantum-correlation contributions~\cite{libero2005density,klaus2}. This provides an efficient computational framework for treating large-scale spatially inhomogeneous spin systems, including impurities, boundary effects, and complex lattice geometries, at a drastically reduced numerical cost~\cite{klaus2,IJQQ}.

While tensor-network methods such as DMRG \cite{white1992density,schollwock2005density} can solve one-dimensional spin chains of moderate size, computational cost becomes a bottleneck in scenarios requiring repeated evaluations, such as in statistical averaging over random-bond disorder \cite{wada2022adaptive,faria2026signatures}, inverse-problem fitting of exchange parameters to experimental data~\cite{johnston2000thermodynamics}, or in optimization of inhomogeneous spin architectures for quantum information protocols~\cite{bose2003quantum,irene}. In addition, chains with large-$S$ make the calculations very demanding \cite{lou,peters2012ground,hallberg1996critical}. Thus, an LSA closed form functional offers a complementary tool: it trades marginal precision ($\sim 1\%$) for orders-of-magnitude gains in computational speed and trivial scaling with both system size $N$ and spin magnitude $S$.

In this work, we consider the simplest inhomogeneity that can be introduced into the traditional Heisenberg model, a spatial alternation in the exchange coupling between neighboring spins along the chain. This system is known as the alternating Heisenberg chain (AHC). More specifically, in the AHC, neighboring spins are alternately coupled with exchange strengths $J$ and $\alpha J$ ($\alpha \ge 0$), breaking the full translational symmetry present in the uniform Heisenberg chain. In realistic materials, however, the effective exchange interactions between neighboring magnetic moments are rarely uniform; they can vary strongly with interionic separation and orbital degrees of freedom~\cite{coey2010magnetism,picoli2022non}. In particular, alternating spin chains are realized in a variety of compounds featuring two distinct structurally inequivalent superexchange paths, such as $(\mathrm{VO})_2\mathrm{P}_2\mathrm{O}_7$ and $\mathrm{Cu}(\mathrm{NO}_3)_2\cdot 2.5\mathrm{H}_2\mathrm{O}$ \cite{nordio1966spin}. Alternating chains can also arise as a result of the spin-Peierls transition in one-dimensional Heisenberg antiferromagnets, where a spontaneous spatial dimerization of the lattice lowers the magnetic GSE. Prominent examples of spin-Peierls systems include $\mathrm{CuGeO}_3$ and $\alpha' \text{-}\mathrm{NaV}_2\mathrm{O}_5$ \cite{barnes}.

Given the importance of the alternating Heisenberg model, this work focuses on formulating an LSA functional within the DFT framework for this class of systems with arbitrary coupling strengths $\alpha$ and spin quantum numbers $S$. We first use DMRG to compute the GSE of open alternating Heisenberg chains for $S = 1/2$, $S = 1$, and $S = 3/2$. Based on our thermodynamic-limit extrapolation of these DMRG results, we propose an empirical crossover function for the GSE per site for any $\alpha\ge 0$ and spin-$S$ that captures the complete parameter regime with a relative error below $1\%$. Finally, by incorporating this crossover function into the DFT framework, we demonstrate that our functional accurately predicts the GSE of finite chains, as well as heterogeneous mixed-spin island models with errors smaller than $1\%$ and $1.5\%$, respectively, providing a computationally inexpensive approach to estimate ground-state energies without resorting to full many-body calculations.

This paper is organized as follows. Section~\ref{sec:model} reviews the bond-alternating Heisenberg model and its fundamental properties. Section~\ref{sec:numerical_results} describes the DMRG procedure used to obtain the finite-size GSE and analyze the corresponding results. In Sec.~\ref{sec:analytical} we propose a closed-form analytical expression for the GSE density applicable to arbitrary spin-$S$ and dimerization strengths $\alpha$, empirically derived from our thermodynamic-limit DMRG benchmarks. Finally, in Sec.~\ref{sec:functional} we utilize this expression to formulate the LSA functional and demonstrate its application to inhomogeneous spin systems: finite chain systems and the mixed-spin island model.

\section{The Heisenberg Model}\label{sec:model}

The one-dimensional Heisenberg model describes localized 
spins $\hat{\mathbf{S}}_\ell$ coupled via nearest-neighbor exchange interactions $J_\ell$, governed by the Hamiltonian
\begin{equation}
\hat{H} = \sum_{\ell=1}^{\infty} J_\ell\; \hat{\mathbf{S}}_{\ell} \cdot \hat{\mathbf{S}}_{\ell+1} \;.
\label{eq:heis} 
\end{equation}

Despite its apparent simplicity, this Hamiltonian describes a highly non-trivial quantum system. Early studies were restricted to spin-1/2 chains with full translational symmetry, considering both ferromagnetic ($J_\ell\equiv J<0$) or  antiferromagnetic ($J_\ell\equiv J>0$) ordering. For the ferromagnetic case, the exact ground state corresponds to the mean-field solution with all spins aligned in parallel. Exploiting the conservation of the total spin $z$-component, F. Bloch~\cite{bloch} introduced the concept of spin waves and obtained the exact excitation spectrum within the single-spin-flip subspace. Shortly thereafter, Bethe obtained the energies for an arbitrary number of reversed spins by introducing the Bethe-ansatz~\cite{bethe}.

In contrast, for antiferromagnetic coupling, even the ground state is highly non-trivial, marked by strong quantum fluctuations. The mean-field solution represented by the Néel state serves only as a rough approximation, yielding a GSE of $-0.25$ per spin, which deviates significantly from the true quantum ground state.  Using the Bethe-ansatz, Hulthén \cite{hulthen} derived the exact GSE per spin for the isotropic infinite spin-1/2 chain, given by $e_0=1/4-\ln2\approx-0.443147$.

A major limitation of these exact solutions stems from the assumption of full translational symmetry. Modern developments in material science and quantum technologies often feature spatial inhomogeneities, such as impurity spins, bond defects, or boundary effects in finite-size systems, which are incompatible with translational symmetry. Based on those ideas, we consider a bond-alternating one-dimensional Heisenberg chain (AHC), whose Hamiltonian is 
\begin{equation}\label{eq:cadeia_alter}
\hat{H} = J \sum_{n=1}^{\infty} \left( \hat{\mathbf{S}}_{2n-1} \cdot \hat{\mathbf{S}}_{2n} + \alpha \, \hat{\mathbf{S}}_{2n} \cdot \hat{\mathbf{S}}_{2n+1} \right) \;,
\end{equation}
\noindent where $\alpha>0$ parameterizes the strength of the bond alternation such that, for $\alpha=1$, the chain recovers the full translational invariance. An equivalent parameterization frequently encountered in the literature expresses the alternating interaction strengths as $\mathcal{J}(1+\delta)$ and $\mathcal{J}(1-\delta)$, which corresponds to our formulation via $\mathcal{J}=J(1+\alpha)/2$ and $\delta=(1-\alpha)/(1+\alpha)$. 

Affleck and Haldane~\cite{affleck1987critical} were the first to thoroughly map the critical points for the Heisenberg model defined in Eq.~\eqref{eq:cadeia_alter} for arbitrary values of the spin. They established that there are $2S$ gapless (critical) points in the region $0 < \alpha < \infty$ ($-1 < \delta < 1$). For $S = 1/2$, the gap closes at $\alpha = 1$ ($\delta = 0$), where the full translational symmetry is recovered and Haldane's conjecture states that the spectrum is gapless. For $S = 1$, the gap closes at $\alpha = 3/5$ and $\alpha = 5/3$ ($\delta = \pm 0.25$); there is no gap closure at $\alpha=1$ ($\delta = 0$), since the uniform Heisenberg model exhibits the Haldane gap at this point. For $S = 3/2$ three critical points appear in $\alpha = 1$ ($\delta = 0$), $\alpha = 0.20$ and $\alpha = 5.0$ ($\delta = \pm 2/3$)~\cite{yajima1996s}. In the following, we examine the critical behavior of chains with $S = 1/2$ or $S = 1$, investigating the derivatives of the GSE with respect to $\alpha$.

Regarding the GSE per site of the Hamiltonian (1), $e_0(S,\alpha)$, it obeys the important relation
\begin{equation}
e_0(S,\alpha) = \alpha \, e_0(S,1/\alpha) \;,
\label{eq:e0}
\end{equation}
\noindent which follows directly from the form of the Hamiltonian and can be easily verified by setting $J \to J/\alpha$ in Eq.~\eqref{eq:cadeia_alter}. That relation works as a duality map, since any GSE for $\alpha>1$ can be obtained from the GSE for $1/\alpha$. 

Much of the research in this area has focused on finding closed-form expressions to approximate the GSE for any spin $S$ and bound strength $\alpha$. For example, Barnes \textit{et al.} in Ref.~\cite{barnes} developed a series expansion up to the ninth order in $\alpha$, restricted to $S=1/2$ and $0 \le \alpha < 1$. Even for $\alpha=1$, this approximation gives a good estimate of $-0.441325$, which is only $0.4\%$ off the Bethe-ansatz result. For $1 \le S \le 5$ and $\alpha=1$, Lou et al.~\cite{lou} obtained $e_0(S,1)$ using DMRG. These authors also developed an analytical expression for $e_0(S,1)$ in powers of $1/S$, valid for $S \ge 1$.

Some first-principles calculations have also been attempted, for example, exploring non-linear spin wave theory, Anderson~\cite{and} and Oguchi~\cite{oguchi} obtained an approximation for the GSE:
\begin{equation}
e_0(S,1) \approx e_0^{\text{nlsw}}(S,1) = -\left(S+\frac{\xi}{2}\right)^2 \,,
\label{eq:e0nlsw}
\end{equation}
\noindent where $\xi = 1 - 2/\pi$. Linear spin-wave expression $e_0^{\text{sw}} = -S(S+1)+2S/\pi$ is obtained from $e_0^{\text{nlsw}}(S,1)$ neglecting the small term $\xi^2/4$. Neither approximation gives a reasonable value for spin $1/2$, but both work well for $S \ge 1$, especially the non-linear formulation.

For $S \ne 1/2$ and $\alpha \ne 1$, there is no analytical expression for GSE. Therefore, in this work, we formulate an empirical function for the GSE that is valid for arbitrary $S$ and $\alpha$. This closed-form expression shows quantitative agreement with our DMRG benchmark calculations, exhibiting a maximum relative error of less than $1 \%$ across the entire parameter space.

\section{Numerical Results}\label{sec:numerical_results}

In Sec.~\ref{sec:model}, we introduced the bond-alternating Heisenberg spin-$S$ model for infinite chains and discussed its fundamental properties. Here, however, we step back and investigate this model for finite systems of $N$ spins using DMRG, then extrapolate to the thermodynamic limit ($N\to\infty$) to obtain the GSE of the infinite chain across various coupling strengths $\alpha$ and spin values $S$.

\begin{table*}[!t]
\begin{ruledtabular}
\hspace{-2cm}
\begin{tabular}{|c|ccc|ccc|ccc|} \hline
 & 
\multicolumn{3}{c|}{S = 1/2}  &
\multicolumn{3}{c|}{S = 1} &
\multicolumn{3}{c|}{S = 3/2} \\ \hline
$N$ &0.25 &0.5 &1 &0.25 &0.5 &1 &0.25 &0.5 &1  \\ \hline
5  &0.303916 &0.317567 &0.385577  &0.827040 &0.908356 &1.166042 &1.588022 &1.799059 &2.343653  \\
10 &0.377499 &0.385715 &0.425803  &1.017634 &1.073595 &1.289456 &1.935500 &2.105730 &2.600538  \\
15 &0.353390 &0.364855 &0.427795  &0.957137 &1.033994 &1.321802 &1.830955 &2.055583 &2.669788  \\
20 &0.377813 &0.387090 &0.434124  &1.019888 &1.083998 &1.341999 &1.943552 &2.141639 &2.712039  \\
25 &0.363285 &0.374299 &0.434528  &0.983139 &1.058239 &1.353264 &1.879219 &2.105874 &2.733425  \\
30 &0.377918 &0.387549 &0.437045  &1.020639 &1.087483 &1.361331 &1.946237 &2.154302 &2.750297  \\
35 &0.367526 &0.378347 &0.437188  &0.994282 &1.068591 &1.366976 &1.899901 &2.127463 &2.760597  \\
40 &0.377970 &0.387778 &0.438537  &1.021014 &1.089227 &1.371293 &1.947580 &2.160862 &2.769627  \\
45 &0.369882 &0.380595 &0.438602  &1.000473 &1.074340 &1.374635 &1.911391 &2.139502 &2.775672  \\
50 &0.378002 &0.387915 &0.439442  &1.021240 &1.090273 &1.377319 &1.948385 &2.164909 &2.781288  \\
60 &0.378023 &0.388007 &0.440050  &1.021390 &1.090979 &1.381346 &1.948922 &2.167668 &2.789086  \\
70 &0.378038 &0.388073 &0.440487  &1.021497 &1.091468 &1.384222 &1.949306 &2.169667 &2.794668  \\
80 &0.378049 &0.388122 &0.440815  &1.021578 &1.091842 &1.386380 &1.949593 &2.171182 &2.798861  \\
90 &0.378058 &0.388160 &0.441072  &1.021641 &1.092133 &1.388058 &1.949817 &2.172375 &2.802126  \\
100 &0.378065 &0.388191 &0.441277 &1.021691 &1.092365 &1.389401 &1.949996 &2.173334 &2.804740  \\
125 &0.375159 &0.385632 &0.441588 &1.014341 &1.087215 &1.391817 &1.937130 &2.166662 &2.809397  \\
150 &0.378085 &0.388282 &0.441897 &1.021841 &1.093062 &1.393429 &1.950533 &2.176219 &2.812591  \\
175 &0.376007 &0.386442 &0.442043 &1.016570 &1.089284 &1.394579 &1.941266 &2.171043 &2.814811  \\
200 &0.378096 &0.388328 &0.442208 &1.021916 &1.093411 &1.395442 &1.950802 &2.177663 &2.816524  \\
250 &0.378102 &0.388356 &0.442395 &1.021961 &1.093620 &1.396651 &1.950963 &2.178529 &2.818885  \\ 
300 &0.378106 &0.388374 &0.442520 &1.021991 &1.093760 &1.397456 &1.951070 &2.179107 &2.820459  \\
350 &0.378109 &0.388387 &0.442609 &1.022013 &1.093860 &1.398032 &1.951147 &2.179519 &2.821584  \\
400 &0.378112 &0.388397 &0.442676 &1.022029 &1.093934 &1.398463 &1.951205 &2.179829 &2.822428  \\
450 &0.378113 &0.388405 &0.442728 &1.022041 &1.093992 &1.398799 &1.951249 &2.180069 &2.823084  \\
500 &0.378115 &0.388411 &0.442770 &1.022051 &1.094039 &1.399067 &1.951285 &2.180262 &2.823609 \\ \hline
$N \rightarrow \infty$ &0.378127  &0.388466 & 0.443147  &1.022141  &1.094457  &1.401484   &1.951607 &2.181995 &2.828335
\\ \hline
\small{Literature} &0.378127 &0.388465 &0.443147  & {\bf ---}  &{\bf  ---}  &1.401484 
&{\bf ---} & \bf{---} & 2.828330 \\ \hline
Eq. (\ref{eq:e0sa}) &0.377130 &0.387047 &0.443147 &1.025093  &1.100371 &1.401484 &1.965311 &2.168422 &2.828330 \\ \hline
\end{tabular}
\caption{Negative of the GSE per spin for open-boundary, alternating chains of Type-I (sequence $J-\alpha J-J-\alpha J ...$), for $N$ spins $S\in\{1/2,1,3/2\}$ and 
$\alpha \in \{0.25, 0.5, 1 \}$. It is shown the $N \rightarrow \infty$ limit obtained using Eq. (\ref{eq:ebulk}) and also the known values reported in the literature \cite{barnes,lou}. The last line contains the results obtained from the crossover function, Eq. (\ref{eq:e0sa}). Its performance is slight inferior around $\alpha=0.5$, since it is built to yield the correct limits in $\alpha=0$ and $\alpha=1$. }
\label{table:DMRG_energies}
\end{ruledtabular}
\end{table*}

\subsection{DMRG for alternating chains}\label{sec:DMRG}

To obtain the GSE, we employ the density matrix renormalization group (DMRG) method, which provides a variational optimization of the ground-state matrix product state. To perform the entire set of calculations, we utilize the TensorKit library~\cite{devos2025tensorkit} together with the MPSKit package, employing its built-in implementations of both the two-site and one-site DMRG algorithms. This framework allows us to explicitly exploit the non-Abelian spin-rotation symmetry $\mathrm{SU}(2)$ of the model, thus significantly reducing the computational cost required to determine the energy of the ground state.

For the singular value decomposition (SVD) truncation in the DMRG optimization scheme, we use a cutoff of $10^{-10}$ or smaller, depending on the system parameters, and impose a maximum bond dimension of $D=2000$. To initialize the ground-state search, we start from a Néel state and perform initial sweeps using the two-site DMRG procedure. Subsequently, we refine the ground-state matrix product state using the one-site DMRG algorithm. To monitor GSE convergence during the DMRG sweeps, we use the energy variance as a stringent criterion. Specifically, DMRG calculations are considered to have convergent energy variances less than $10^{-8}$.

For finite chains, the GSE per site is affected by boundary effects, particularly under open boundary conditions. To estimate the ground-state energy density in the thermodynamic limit, we consider two distinct strategies that agree within $10^{-6}$. The first strategy calculates the bulk energy density directly from the local expectation values in the center of the chain. In particular, considering the two bonds surrounding the central site, we have \cite{schollwock2005density}
\begin{equation}
\begin{split}
e_0^{\mathrm{bulk}}(S,\alpha) &= J_{\frac{N}{2}-1} \left\langle \vec{S}_{\frac{N}{2}-1}\cdot\vec{S}_{\frac{N}{2}} \right\rangle + J_{\frac{N}{2}} \left\langle \vec{S}_{\frac{N}{2}} \cdot\vec{S}_{\frac{N}{2}+1} \right\rangle .
\label{eq:ebulk}
\end{split}
\end{equation}

\noindent The quantity $e_0^{\mathrm{bulk}}$ directly probes the local energy in the central region of the system, where the boundary effects are minimal. Consequently, $e_0^{\mathrm{bulk}}$ converges rapidly with increasing system size $N$ toward its thermodynamic-limit value, allowing us to accurately extract the infinite-chain GSE from moderately sized systems.

The second strategy extrapolates the finite-size GSE toward the thermodynamic limit using the two-site bulk energy subtraction scheme, that is,
\begin{equation}
e_0^{(\infty)}(S,\alpha) = \frac{E_0^{(N+2)}(S,\alpha) - E_0^{(N)}(S,\alpha)}{2} ,
\label{eq:ebulk2}
\end{equation}
\noindent where $E_0^{(N)}$ is the GSE for $N$ sites. Although this procedure converges more slowly than the central bulk energy scheme defined in Eq.~\eqref{eq:ebulk}, it yields fully equivalent results in the limit of large $N$.

\subsection{Ground-state Energy}

For finite systems with $N$ spins $S$ under open boundary conditions, there are two inequivalent coupling arrangements along the chain: in the Type-I configuration, the exchange interaction sequence between neighboring spins starts with the primary coupling $J$, following the pattern $J - \alpha J - J - \alpha J \dots$, yielding a total GSE for a fixed $S$ denoted by $E_0^{(\text{I})}(J, \alpha J)$, while in the Type-II configuration, the exchange interaction sequence starts with the alternating coupling $\alpha J$, following the pattern $\alpha J - J - \alpha J - J \dots$, with a corresponding total GS $E_0^{(\text{II})}(\alpha J, J)$ for a fixed spin $S$.

Due to broken translational invariance in finite open chains, $E_0^{(\text{I})}$ and $E_0^{(\text{II})}$ are not degenerate for finite $N$ when $\alpha \neq 1$. However, the GSE of the two geometries are related by an exact mapping. Specifically, for odd $N$,
\begin{equation}
    E_0^{(\text{I})}(J,\alpha J) = E_0^{(\text{II})}(\alpha J,J) = \alpha \, E_0^{(\text{I})}(J,J/\alpha) \;,
\label{eq:oddN}
\end{equation}
\noindent whereas for even $N$, we obtain
\begin{equation}
    E_0^{(\text{I})}(J,\alpha J) = \alpha \, E_0^{(\text{II})}(J/\alpha,J) \;.
    \label{eq:evenN}
\end{equation}
\noindent These relations are a direct consequence of the Hamiltonian in Eq.~\eqref{eq:cadeia_alter}, and allow mapping the GSE for $\alpha>1$ directly from the corresponding spectrum for $\alpha<1$. Both equations also imply Eq.~\eqref{eq:e0} in the thermodynamic limit. 

Table~\ref{table:DMRG_energies} summarizes our DMRG calculations for the negative of the GSE per spin in units of $J$ for Type-I alternating open chains comprising $N$ sites with spin values $S \in \{1/2, 1, 3/2\}$ and for three representative values of the dimerization parameter $\alpha$: 0.25, 0.5 and 1.0.
 
By virtue of the relations in Eqs. \eqref{eq:oddN} and 
\eqref{eq:evenN}, those results can be directly mapped to obtain the energies for the inverse coupling parameter $1/\alpha$ without additional numerical computations. Specifically, applying Eq.~\eqref{eq:oddN} for odd $N$ yields Type-I GSE at the coupling strength $1/\alpha$;  for even $N$, Eq.~\eqref{eq:evenN} provides the corresponding GSE at $1/\alpha$ for alternating chains in the Type-II configuration.

Table~\ref{table:DMRG_energies} also reports the ground-state energy density in the thermodynamic limit ($N \to \infty$), obtained by extrapolating our finite-size DMRG results using the energy subtraction scheme shown in Eq.~\eqref{eq:ebulk} or \eqref{eq:ebulk2}. Both extrapolation procedures agree to the sixth decimal place. 

For the uniform spin-$1/2$ chain ($\alpha=1$), the  finite-size GSE listed in Table~\ref{table:DMRG_energies} show excellent agreement with the exact Bethe-ansatz solutions reported in Ref.~\cite{chico} for system sizes $N = 2^k$ (with $k = 3, 4, 5, \dots$). In addition, in the thermodynamic limit ($N \to \infty$), our extrapolated GSE density reproduces the exact Bethe-ansatz value at $\alpha = 1$ and closely matches the theoretical predictions of Barnes \textit{et al.}~\cite{barnes} for dimerized chains ($\alpha \neq 1$).

In the case of spin-$1$ and spin-$3/2$ chains at $\alpha=1$, direct finite-size comparisons with exact analytical formulas are not possible, as there are no exact Bethe-ansatz solutions for higher-spin isotropic chains. However, our extrapolated values in the thermodynamic limit ($N \to \infty$) are in excellent agreement with the results of Lou \textit{et al.}~\cite{lou} that match within $10^{-6}$ for $S = 1$ and $10^{-5}$ for $S = 3/2$.

\section{Analytical expression for ground state energy}\label{sec:analytical}

\begin{figure}[!t]
        \centering
        \includegraphics[width=1.0\linewidth]{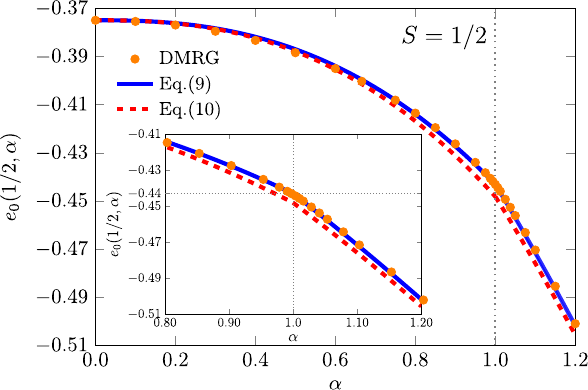}
        \caption{DMRG data ($\bullet$) for the GSE $e_0(1/2,\alpha)$ as a function of $\alpha$, fitted by the crossover function, Eq. (\ref{eq:e0sa}). The fits use either the Bethe-ansatz value $e_0(1/2,1) = -0.443147$ (solid line) or the NLSW result from Eq. (\ref{eq:e0nlsw}) (dashed line). The inset highlights the change in curvature of $e_0(1/2,\alpha)$ at the critical point $\alpha=1$, signaling a change in the nature of the ground state at this point. The deviations among the data and the fitting curve is less than $0.7 \%$.
        }  
\label{fig:ana_p_num}
\end{figure}

As highlighted above, significant effort has been put into deriving analytical forms for GSE for arbitrary spin $S$ and bond strength $\alpha$. However, a notable gap remains: there is no analytical expression for $S \ne 1/2$ and $\alpha \ne 1$. Based on our thermodynamic-limit DMRG results from Table~\ref{table:DMRG_energies}, we propose a crossover function, $e_0^{\text{cf}}(S,\alpha)$, for any spin $S$ in the regime $0\le\alpha\le1$, connecting two well-defined limits, the limit of free dimers ($\alpha=0$) and the uniform isotropic chain ($\alpha=1$):
\begin{equation}
    e_0^{\text{cf}}(S,\alpha \le 1) = -\frac{S(S+1)}{2} + \left[\frac{S(S+1)}{2} + e_0(S,1)\right] \alpha^\beta \;, 
\label{eq:e0sa} 
\end{equation}
\noindent where $e_0(S,1)$ is taken directly from 
Table~\ref{table:DMRG_energies}, or from references, for example, Ref. \cite{lou}. Alternatively, substituting the analytical spin-wave approximation, Eq.~\eqref{eq:e0nlsw}, yields a fully analytical closed-form expression, but with slightly reduced accuracy compared to the previous equation (particularly for $S=1/2$):
\begin{equation}
    e_0^{\text{cf}}(S,\alpha \le 1) = -\frac{S(S+1)}{2} + \left[\frac{S(S+1)}{2}-\left(S+\frac{\xi}{2}\right)^2\right] \alpha^\beta \;. 
\label{eq:e0sa-nlsw} 
\end{equation}

The exponent $\beta$ was empirically found by fitting Eq.~\eqref{eq:e0sa} to numerical data for many values of $\alpha$ and $S\in\{1/2,1,3/2,2\}$. We find that the best exponent $\beta(S)$ is 
\begin{equation}
\beta = {1+\frac{1+(11-3/S)/8S}{S+1}} \,.
\label{eq:beta}
\end{equation}

By construction, Eq.~\eqref{eq:e0sa} is exact in the limit of free dimers $\alpha=0$ and recovers the DMRG result $e_0(S,1)$ in $\alpha=1$. Furthermore, in the large spin limit, $S\gg 1/2$, it yields the correct mean-field result 
\begin{equation}
e_0^{\text{cf}}(S\rightarrow \infty, \alpha)=-(1+\alpha)\frac{S^2}{2}\;.
\end{equation}
\noindent To obtain the GSE in the strong coupling regime ($\alpha\gg1$), we combine Eq.~\eqref{eq:e0sa} and Eq.~\eqref{eq:e0}, so that, in the limit of large $\alpha$, we recover the expected asymptotic form
\begin{equation}
    e_0^{\text{cf}}(S,\alpha \gg1) = - \alpha \frac{S(S+1)}{2}\;.
\end{equation}

Figure~\ref{fig:ana_p_num} shows our DMRG data for the GSE in the infinite chain limit for spin-$1/2$ as a function of $\alpha$ (solid points). The blue line represents our crossover function, Eq.~\eqref{eq:e0sa}) considering $e_0(S,1)$ from Table~\ref{table:DMRG_energies}. The discordance is always less than $0.7 \%$, indicating that the function captures the essential of the crossover between the two well-known limits $\alpha=0$ and $\alpha=1$. The red dashed line also represents our crossover function, but using Eq.~\eqref{eq:e0sa-nlsw}, resulting in a less accurate fitting. Figure~\ref{fig:ana_p_num} illustrates these results up to $\alpha=1.2$, but the agreement is even better for higher values of $\alpha$. 

\begin{figure}[!t]
        \centering
        \includegraphics[width=1\linewidth]{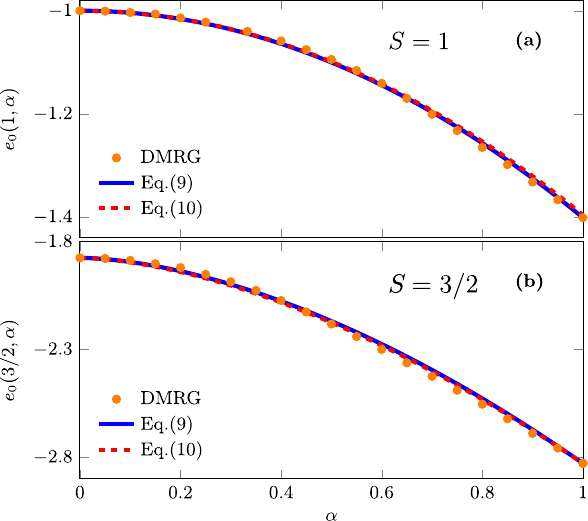}
        \caption{DMRG data ($\bullet$) for the GSE, $e_0(1,\alpha)$ in (a) and $e_0(3/2,\alpha)$ in (b), as a function of $\alpha$. The DMRG data are fitted by the crossover function, Eq. (\ref{eq:e0sa}), using $e_0(S,1)$ from Table~\ref{table:DMRG_energies} (solid lines), or from Eq. (\ref{eq:e0sa-nlsw}) (dashed lines). The deviations among the data and the curves are less than $0.5 \% $.}
\label{fig:spin1}
\end{figure}

For chains with spin $S = 1$ or $S = 3/2$, Fig.~\ref{fig:spin1} shows that the crossover function also agrees well with the DMRG data ($\bullet$), whether using the extrapolated values from Table~\ref{table:DMRG_energies} for $e_0(S,1)$ (solid lines) or the non-linear spin wave expression of Eq.~\eqref{eq:e0nlsw} (dashed lines). Unlike the spin-$1/2$ case, these curves lack pronounced visual features, such as abrupt changes in local curvature. However, as shown in the next section, the first derivative of $e_0(S,\alpha)$ reveals a rich structure of critical points, and the crossover function quantitatively reproduces the DMRG data everywhere except in the immediate vicinity of those points.

As a final remark in this Section, Barnes expansion~\cite{barnes} for $e_0(1/2,\alpha)$ is slightly more accurate than our crossover function, particularly for $\alpha \approx 0.5$ (see Table~\ref{table:DMRG_energies} for comparison), but it is intended exclusively for $S = 1/2$. As Fig.~\ref{fig:spin1} indicates, and as our additional numerical data further corroborate, the approximate crossover function performs well even for higher spin values.

\subsection{Ground-state energy derivatives }

As reported by Affleck and Haldane \cite{affleck1987critical}, the energy of the ground state exhibits $2S$ critical points in the interval $0 \le \alpha < \infty$, corresponding to $2S$ distinct critical values of $\alpha$ at which the spin gap between the ground state and the first excited state closes~\cite{affleck1987critical,yajima1996s}. This behavior is particularly pronounced in the first derivative of $e_0(S,\alpha)$. To compute the first derivative of the GSE with respect to $\alpha$ with high precision, we employ the Hellmann-Feynman theorem, evaluating the derivative directly as
\begin{equation}
    \frac{d e_0(\alpha)}{d\alpha}=\langle \psi_0\left|\frac{dH}{d\alpha}\right|\psi_0\rangle\;,
\end{equation}
\noindent where $|\psi_0\rangle$ denotes the variationally optimized ground state using the DMRG procedure. Numerically, we evaluate this expectation value by contracting the ground-state matrix product state (MPS) with the matrix product operator (MPO) representing the derivative of the Hamiltonian in Eq.~\eqref{eq:cadeia_alter} with respect to $\alpha$. Computing the derivative via the Hellmann-Feynman theorem is both more accurate and computationally cheaper than employing finite-difference approximations, as it avoids truncation-error amplification and requires only a single ground-state optimization per parameter point.

\begin{figure}[!t]
        \centering
        \includegraphics[width=1\linewidth]{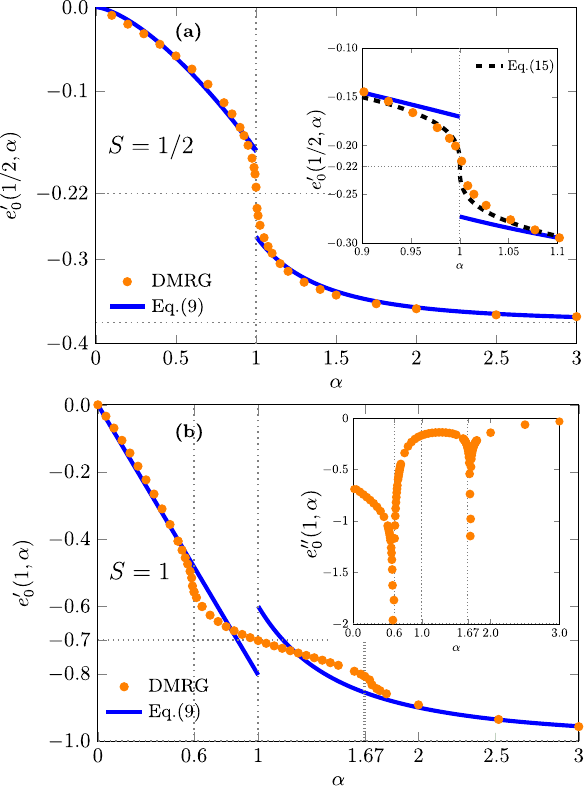}
        \caption{DMRG data ($\bullet$) for the derivatives of (a) $e_0(1/2,\alpha)$ and (b) $e_0(1,\alpha)$, both calculated using the Hellmann-Feynman theorem for finite chains of $N=1000$ spins.  The crossover function fits (solid lines) remain accurate outside the immediate vicinity of the critical points, where the curves display pronounced changes in curvature. For $S=1/2$ and near $\alpha = 1$, the data are better described by Eq. (\ref{eq:criticalfit}), as shown in the inset (dotted lines). For $S=1$, the DMRG data oscillate in the interval between the critical points at $\alpha=3/5$ and $\alpha=5/3$, with the crossover functions remaining relatively close to the data. For chains with higher spin values, this proximity is higher and the oscillation amplitude are significantly reduced. The valleys in the second derivative displayed in the inset of (b) localize the critical values of $\alpha$, which for $N \to \infty$, approach the exact theoretical critical points \cite{affleck1987critical}.}        
\label{fig:derivadas}
\end{figure}

For $S=1/2$ the critical point occurs at $\alpha=1$, as depicted in Fig.~\ref{fig:derivadas}(a) by the pronounced drop in $e_0'(1/2,\alpha)$ near $\alpha=1$. In the inset of Fig.~\ref{fig:ana_p_num}, a sudden change in the curvature of $e_0(1/2,\alpha)$ at $\alpha=1$ is also visible. The derivative in $\alpha$ of our crossover function also fits $e_0'(1/2,\alpha)$ quite well (solid line), except near the critical point in the short interval $0.9 < \alpha < 1.1$, where the data are better described by the empirical function

\begin{equation}
e_0'(\frac{1}{2},\alpha \rightarrow 1^{\pm}) - \frac{e_0(\frac{1}{2},1)}{2} \approx   [\pm(\alpha-1)]^{1/3} \,,
\label{eq:criticalfit}
\end{equation}
whose power-law scaling of the derivative close to $\alpha = 1$ ($\delta = 0$) is in agreement with the dependence $\delta^{4/3}$ on the GSE predicted by Cross and Fisher in Ref.~\cite{cross1979new} and verified numerically by Barnes \textit{et al}~\cite{barnes}.

For chains of spins 1, the critical points occur at $\alpha=3/5$ and $\alpha=5/3$~\cite{yajima1996s}, as shown in Fig.~\ref{fig:derivadas}(b). But differently from the case of spins 1/2, here there is no visible feature in $e_0(1,\alpha)$ at these critical points, at least in the scale of Fig.~\ref{fig:spin1}(b). Therefore, the first derivative plays an important role, clearly revealing the critical points as an abrupt change in the slopes of $e_0'(S,\alpha)$. The precise locations of these critical points are better obtained by the second derivative $e_0''(1,\alpha)$, as shown by the valleys in the inset of 
Fig.~\ref{fig:derivadas}(b).

We note that for spin-1 chains, the first derivative of our crossover function fits the data outside the interval $0.6 < \alpha < 1.7$, which is a wider range than that observed for spin-$1/2$ chains. However, Fig.~\ref{fig:derivadas}(b) reveals that the data and the crossover function closely approximate each other, intertwining within this interval. This is the tendency for chains of higher spins, it being easy to prove that for $S\gg 1 $,
\begin{equation}
    \left|\frac{(e_{0}^{\text{cf}})'(S,\alpha \rightarrow 1^+)-(e_{0}^{\text{cf}})'(S,\alpha \rightarrow 1^-)}{(e_{0}^{\text{cf}})'(S,\alpha \rightarrow 1^+)+(e_{0}^{\text{cf}})'(S,\alpha \rightarrow 1^-)}\right| = \frac{\xi}{S} + \mathcal{O}(S^{-2}) \,,
\end{equation} 
\noindent being $\xi = 1-2/\pi$. Therefore, the discontinuity of $(e_0^{\text{cf}})'(S,\alpha)$ in $\alpha=1$ becomes relatively smaller for chains of larger spins.
This is consistent with the mean-field limit, where there is no discontinuity.    

It should be noted that integrating the derivative of our crossover function from $\alpha = 0$ to $\alpha = 1$ produces the exact difference $e_0(S,1) - e_0(S,0) = e_0(S,1) + S(S+1)/2$. An analogous behavior holds for the integral from $\alpha = 1$ to arbitrary $\alpha \gg 1$ through the duality mapping, Eq.~\eqref{eq:e0}. Consequently, the DMRG data (orange dots) and the solid blue curves in Fig.~\ref{fig:derivadas} intertwine precisely to preserve these integrated areas, keeping both curves close to each other along the $\alpha$ interval, with deviations typically $1\%$. In addition, the crossover function, and also the DMRG data, obey the rule $e_0'(S,\alpha \rightarrow 1^+) + e_0'(S,\alpha \rightarrow 1^-) = e_0(S,1)$, deduced directly from Eq.~\eqref{eq:e0}. 

Despite the non-physical discontinuity of the first derivative of our crossover function at $\alpha=1$, consequence of the duality mapping applied to a simple power law function, Eq.~\eqref{eq:e0sa}, and in spite of its limitation to describe the vicinity of the critical points, the performance of $e_0^{\text{cf}}(S,\alpha)$ in reproducing the GSE data encourages us to employ it as a starting point to construct an energy functional within the framework of density functional theory (DFT). With this functional, we can obtain fast and accurate estimates for the GSE of finite alternating chains in two distinct scenarios: (i) finite chain of spins $S$ or (ii) mixed-spin chains.

\section{Spin-density functional for alternating chains}\label{sec:functional}

Computing ground-state properties of large chains of spin-$S$ requires substantial computational time and memory resources to achieve high numerical precision, particularly for inhomogeneous systems. Therefore, it would be desirable to have analytical expressions for the GSE, even with some sacrifice in precision. The most straightforward expression that comes to mind is the mean-field spin energy functional per site
\begin{equation}
    e_0^{\text{MF}}[\{\vec{S}_i\},\alpha] = \frac{1}{N}\sum_{i=1}^{N-1} J_i(\alpha) \vec{S}_i \cdot \vec{S}_{i+1} \;,
\label{eq:MF}
\end{equation}
\noindent where $J_i(\alpha)$ specifies the position-dependent exchange coupling along the chain. The GSE estimates obtained from this mean-field expression show significant deviations from the DMRG results in Table~\ref{table:DMRG_energies}, with relative errors reaching $50\%$ for spin-$1/2$, $30\%$ for spin-$1$, and $25\%$ for spin-$3/2$.

Significantly more accurate estimates can be achieved using the extension of DFT to the Heisenberg model~\cite{klaus1,libero2005density,klaus2,IJQQ, capelle2013density}, which expresses the GSE as a functional of the local classical-spin distribution \(\{\vec{S}_i\}\). Grounded in the Hohenberg-Kohn theorem for Heisenberg-like systems \cite{klaus1}, this framework partitions the exact energy into a classical mean-field functional and a quantum correlation term:
\begin{equation}
    e_0[\{\vec{S}_i\}, \alpha] = e_0^{\text{MF}}[\{\vec{S}_i\}, \alpha] + e_c[\{\vec{S}_i\}, \alpha] \;.
    \label{eq:E0}
\end{equation}

Our goal is to construct a closed-form for the correlation spin functional $e_c[\{\vec{S}_i\},\alpha]$. We proceed in analogy to the well-known local-density approximation (LDA) in electronic DFT, but here we formulate a local-spin approximation (LSA), $S \rightarrow S_i$:
 \begin{equation}
     e_c[\{\vec{S}_i\},\alpha] \approx \frac{1}{N}\sum_{i=1}^N e_c(S,\alpha) |_{S\rightarrow S_i} \;,
\label{eq:Ec} \end{equation}
where the correlation function per spin, $e_c(S,\alpha)$, is defined as the difference between the exact GSE, or any approximation better than the mean field, for instance $e_0^{\text{cf}}(S,\alpha)$, and its mean field counterpart
$e_0^{\text{MF}}(S,\alpha)=-0.5(1+\alpha)S^2$, both evaluated in an alternating chain with all spins $S$.  Substituting our empirical crossover function, Eq.~\eqref{eq:e0sa}, into this definition for the alternating spin-$S$ chain, one obtains the following:
\begin{eqnarray}
    e_c(S,\alpha) = \frac{S}{2} (\alpha S -1) + 
    \left[e_0(S,1)+\frac{S(S+1)}{2}\right] \alpha^\beta \;.
\label{eq:ec} \end{eqnarray}
 We can combine this expression and Eq.~\eqref{eq:E0} to evaluate the GSE across a broad spectrum of spin systems, including inhomogeneous configurations.    

It is of interest to note that the LSA is a non perturbative procedure, and in contrast to many functionals in electronic DFT, does not involve any adjustable parameter. Furthermore, in the absence of local fields that break the spin rotational symmetry, no self-consistent procedure (such as the Kohn-Sham scheme) is required, as one only needs to minimize the mean-field term, resulting in the Neèl state. Note also that in Eq.~\eqref{eq:Ec}, the classical spin value $S_i$ at the site $i$ replaces the classical variable $S$ of the homogeneous chain. Thus, Eq.~\eqref{eq:E0} defines an explicit functional of local spins $\{S_i\}$.

We apply this DFT-LSA framework to two distinct physical scenarios: (i) reproducing the finite-size DMRG results in Table~\ref{table:DMRG_energies}, where boundary effects and dimerization induce spatial inhomogeneities; and (ii) estimating the GSE of a heterogeneous mixed-spin chain comprising a central spin-1 island embedded within a spin-1/2 environment.

\begin{figure}[!t]
    \centering
    \includegraphics[width=1\linewidth]{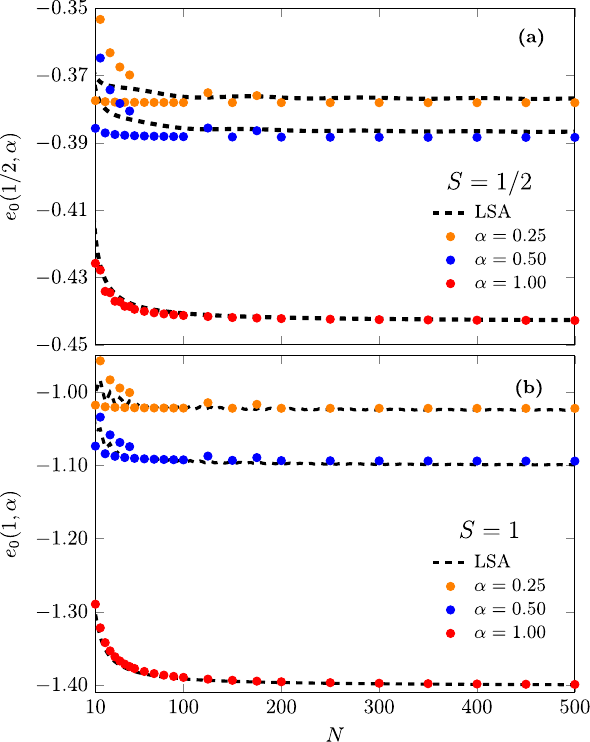}
    \caption{The figures compare the DMRG data ($\bullet$) with the results from the functional (dashed lines), Eqs. (\ref{eq:ec}) and (\ref{eq:e0mf}), for finite open chains of Type I, with $N$ spins 1/2 (a) or $N$ spins 1 (b), for three values of $\alpha$ each. The discordance is less than $1\%$ for $N > 30$ spins in all cases. }
    \label{fig:LSA_finite_chain}
\end{figure}

\subsection{Finite bond-alternating spin chains}
\label{subsec:finite_type1}

In the first application, we consider the GSE calculation for finite-size chains, focusing on the Type-I arrangement analyzed in Sec.~\ref{sec:numerical_results}. For a Type-I alternating open-chain comprising $N$ identical spins $S$, evaluating the mean-field energy functional per spin in Eq.~\eqref{eq:MF} results in
\begin{equation}
    e_0^{\text{MF}}(S,\alpha)= \frac{\left[(2 - N)\alpha-N + (1-\alpha)\; \sin^2\left(N\pi/2\right) \right]}{2N} S^2 \;.
    \label{eq:e0mf}
\end{equation}
\noindent Including the correlation energy, Eq.~\eqref{eq:ec}, we obtain the GSE values for finite chains.

Figure~\ref{fig:LSA_finite_chain} presents the GSE results calculated within the LSA framework (black dashed lines) compared to the DMRG energies of Table~\ref{table:DMRG_energies} (dots), for different chain sizes $N$. The results are shown for three representative coupling strengths, $\alpha \in \{0.25, 0.5, 1\}$, for both spin-$1/2$ and spin-$1$ chains. For isotropic chains ($\alpha = 1$) with $N > 30$, the relative deviation of the LSA calculations from the DMRG benchmarks remains below $1\%$. For small system sizes ($N < 30$), the agreement deteriorates because boundary-induced inhomogeneities become sufficiently pronounced that the local-spin approximation fails to fully capture the local profile. Nevertheless, in the thermodynamic limit ($N \to \infty$), our formulation smoothly approaches the exact GSE, as expected. Analogous calculations performed for higher spins up to $S=3$ yield an accuracy level fully comparable to that shown in that figure.

\subsection{Spin-1 island model}

\begin{figure}[t]
    \centering
    \includegraphics[width=1\linewidth]{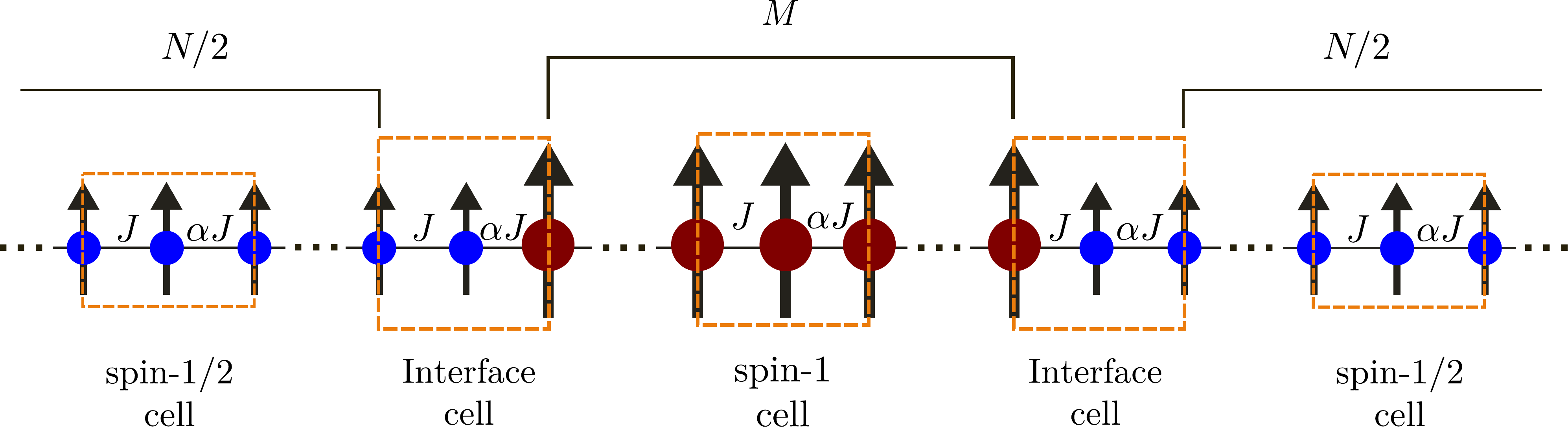}
    \caption{The spin-1 island model consists of $M$ cells of spins 1 surrounded by $N$ cells of spins 1/2. The dashed rectangles illustrate the type of unit cells used in Eq. (\ref{eq:eqisland}). Note the interface cells contain a mix of spins 1/2 and 1, in both sides of the island. For $M = 0$ and $M = 24$, we have homogeneous spin-$1/2$ and spin-$1$ chains, respectively. The spin orientations are just fantasy.}
    \label{fig:island}
\end{figure}

As another application of the functional introduced above, we consider a central island of spin-1 impurities coupled on both sides to spin-1/2 chains, as illustrated in Fig.~\ref{fig:island}. This geometry resembles the spin-chain architectures proposed for quantum computation protocols~\cite{irene}, but here we replace the spatially modulated bond interactions with a central island of distinct spin magnitude, where nearest-neighbor spins interact via an alternating exchange coupling. To evaluate the GSE of such site-inhomogeneous spin chains using Eq.~\eqref{eq:ec}, we partition the system into unit cells indicated in Fig.~\ref{fig:island}. Assuming a uniform dimerization parameter $\alpha$ in all cells, the GSE for a system with $M$ spin-1 cells and $N$ spin-1/2 cells is given by
\begin{eqnarray}
\label{Eeq:E0_island}
E_0 &=& -M (1+\alpha) -
N (1+\alpha)/4 + e_l(\alpha) + e_r(\alpha)
\nonumber \\ &+&  
(2M+1) \, e_c(1,\alpha) +
(2N+1) \, e_c(\frac{1}{2},\alpha)   \;. 
\label{eq:eqisland}
\end{eqnarray}
Here, the first two terms arise from the mean-field contributions, while $e_l(\alpha)$ and $e_r(\alpha)$ denote the exact GSE of the left and right interface-cells flanking the spin-1 island, respectively. Specifically, $e_r(\alpha) = -\left(\alpha + 1 + \sqrt{4\alpha^2-4\alpha+9}\right)/4 = \alpha\,e_l(1/\alpha)$ is obtained by exact diagonalization of a $3 \times 3$ block-Hamiltonian in the $S_z = 1$ sector of the right interface cell. Finally, the last two terms in Eq.~\eqref{Eeq:E0_island} account for the local correlation energies within and outside of the island of spins 1, respectively.

Table~\ref{table:islandtab} summarizes the GSE per site for values of $M$ ranging from $0$ to $24$ spin-1 cells, with a total of 49 spins. We compare the mean field (MF) and the LSA results with those obtained from DMRG simulations, this last using the ITensors library~\cite{fishman2022itensor}, which is well suited for handling chains with site-dependent physical Hilbert spaces. Incorporating the local correlation energy term into the mean-field functional captures the dominant contribution to the total GSE. The minor discrepancies between our functional estimates and the DMRG benchmark data, less than $1.5\%$ across Table~\ref{table:islandtab}, indicate that non-local correlation effects, which are omitted in the present local-spin approximation, remain remarkably small, even in these spatially inhomogeneous spin configurations.

\begin{table}[!t]
\begin{tabular}{|c|ccc|ccc|} \hline \hline
& 
\multicolumn{3}{c|}{$\alpha=0.5$}  &
\multicolumn{3}{c|}{$\alpha=1$} \\ \hline
$M$ &MF &LSA &DMRG  &MF &LSA &DMRG   \\ \hline
0 &0.1837 &0.3832 &0.3812  &0.2449 &0.4380 &0.4390   \\
2 &0.2372 &0.4572 &0.4473  &0.3163 &0.5395 &0.5315  \\
4 &0.2832 & 0.5155 &0.5052 &0.3776 &0.6175 &0.6097 \\
6 &0.3291 &0.5737 &0.5629 &0.4388 &0.6958 &0.6878 \\
8 &0.3750 &0.6319 &0.6206 &0.5000 &0.7740 &0.7658 \\
10 &0.4209 &0.6902 &0.6782 &0.5612 &0.8522 &0.8439 \\
12 &0.4668 &0.7484 &0.7359 &0.6225 &0.9305 &0.9219 \\
14 &0.5128 &0.8066 &0.7935 &0.6837 &1.0087 &0.9998 \\
16 &0.5587 &0.8649 &0.8512 &0.7449 &1.0869 &1.0777 \\ 
18 &0.6046 &0.9231 &0.9088 &0.8061 &1.1652 &1.1553 \\
20 &0.6505 &0.9813 &0.9666 &0.8673 &1.2434 &1.2326 \\
22 &0.6964 &1.0396 &1.0244 &0.9286 &1.3216 &1.3090 \\
24 &0.7347 &1.0851 &1.0760 &0.9796 &1.3811 &1.3768 \\ \hline \hline
\end{tabular}
\caption{Negative of the ground-state energy (GSE) per site as a function of $M$ for a central island of $M$ spin-$1$ unit cells coupled on both sides to spin-$1/2$ chains, forming an open chain of 49 spins in total (as illustrated in Fig.~\ref{fig:island}). Eq.~(\ref{eq:eqisland}) significantly improves upon the mean-field (MF) results, even though it incorporates only local correlations via the local-spin approximation (LSA). The small discrepancies between the LSA and DMRG results, remaining below $1.5\%$, are partially attributable to nonlocal correlations neglected in the functional. It seems the LSA overestimates the correlation energy, giving a slight more negative GSE than the one obtained from DMRG. The limiting cases $M = 0$ and $M = 24$ correspond to homogeneous spin-$1/2$ and spin-$1$ chains, respectively.}
\label{table:islandtab}
\end{table}

\section{Summary}

We compute the ground-state energies (GSEs) of alternating open Heisenberg chains with spin magnitudes ranging from $S = 1/2$ to $3/2$ using the density-matrix renormalization group (DMRG). Based on these results, we propose an analytical crossover function that smoothly interpolates between two well-known limits: isolated dimers and uniform spin chains. Beyond accurately reproducing the thermodynamic-limit DMRG extrapolations, this crossover function also captures the essential behavior of the first derivative of the GSE, except close to the quantum critical points. Furthermore, we construct a spin-density functional within a local spin approximation that reproduces the DMRG ground-state energies of finite open chains with typical deviations on the order of $1\%$.

The primary advantage of the present DFT-LSA formulation is not to replace DMRG for single calculations in one dimension, where tensor-network methods remain the gold standard. Rather, its strength emerges in large-scale parameter explorations—such as modeling finite systems with nonuniform exchange couplings, magnetic impurities, or optimizing the geometry and composition of mixed-spin islands—where the analytical energy evaluation incurs negligible computational overhead. Moreover, this one-dimensional correlation functional provides a natural starting point for constructing approximate functionals for quasi-one-dimensional ladders and coupled-chain networks, where full many-body calculations face severe entanglement-scaling barriers.

\section*{Acknowledgments}

The authors thank Carlo Bellinati for helpful discussions during the development of the DMRG codes. The authors also thank the Center for Mathematical Sciences Applied to Industry. The work of FDP was supported by PhD and internship fellowships from FAPESP (grants 2022/09312-4 and 2024/05637-1).

\bibliography{ref.bib}

\end{document}